\documentclass[sigconf,nonacm]{acmart}

\usepackage{booktabs}
\usepackage{multirow}
\usepackage{graphicx}
\usepackage{amsmath}

\usepackage{amssymb}
\usepackage{xspace}
\usepackage{microtype}
\usepackage{balance}
\usepackage{algorithm}
\usepackage{algorithmic}
\usepackage{subcaption}
\usepackage{tabularx}
\usepackage{array}

\newcommand{\sysname}{AspectRank\xspace}
\newcommand{\eg}{\textit{e.g.,}\xspace}
\newcommand{\ie}{\textit{i.e.,}\xspace}

\setcopyright{none}

\title{Purpose-Aware Product Ranking via LLM-Annotated Aspect Ratings: A User-Centric Evaluation}

\author{Kunal Kunal}
\affiliation{%
  \institution{University of Duisburg-Essen}
  \city{Duisburg}
  \country{Germany}}
\email{kunal.kunal@uni-due.de}

\author{Norbert Fuhr}
\affiliation{%
  \institution{University of Duisburg-Essen}
  \city{Duisburg}
  \country{Germany}}
\email{norbert.fuhr@uni-due.de}

\author{Andrea Papenmeier}
\affiliation{%
  \institution{University of Twente}
  \city{Enschede}
  \country{Netherlands}}
\email{a.papenmeier@utwente.nl}

\begin{abstract}
E-commerce product ranking systems traditionally rely on aggregate star ratings, which fail to capture the diverse needs of users with different usage contexts.
In this paper, we present \sysname, a framework that enriches product ranking with \emph{purpose-aware ratings} derived from large language model (LLM) annotations of user reviews.
We collect a dataset of \textbf{50,949 reviews} covering \textbf{4,834 products} from major e-commerce platforms.
Using an LLM, we automatically annotate each review with one of six user-purpose categories---\textit{Student, Gaming, Professional, Creative, Travel,} and \textit{Personal}---validated against 1,500 manual annotations from two independent annotators (inter-rater Cohen's $\kappa = 0.55$; LLM--human agreement $= 64.7\%$, $\kappa = 0.58$).
We then compute purpose-aware ratings per product by aggregating review-level purpose signals via a weighted scoring formula that accounts for review count, purpose-specific rating, and overall product rating.
To evaluate the practical utility of \sysname, we conduct a user study ($N=50$) via Prolific, presenting 20 interleaved laptops ranked either by a Bayesian average baseline (10 laptops) or by our purpose-aware ranking (10 laptops).
Our ranking yields a statistically significant improvement in nDCG@10 in the \textit{Student} purpose condition ($N=32$, $\Delta=+0.058$, $W=57.0$, $p<0.001$, $d=0.97$, large effect) and in the \textit{Professional} condition ($N=18$, $\Delta=+0.044$, $p<0.001$, $d=1.34$). These results demonstrate that \emph{purpose-aware ratings} can be a relevant signal for product rankings, leveraging important but often not utilized additional information from customers reviews.
\end{abstract}


\begin{document}
\maketitle

\section{Introduction}
\label{sec:intro}

Online product search and ranking are central to the e-commerce experience.
Platforms such as Amazon and eBay serve millions of users daily, each with distinct use cases and priorities.
A student purchasing a laptop places a premium on battery life and portability, while a professional may prioritize processing power and display quality.
Despite these well-established differences, the dominant ranking paradigm continues to rely on a single aggregate star rating, which collapses heterogeneous user feedback into a single scalar and loses all context about \emph{why} a reviewer gave that score~\cite{mcauley2013hidden, pontiki2014semeval}.

Aspect-Based Sentiment Analysis (ABSA) has long sought to address this limitation by decomposing reviews into fine-grained opinion targets~\cite{liu2012sentiment}.
However, most ABSA work focuses on sentiment polarity and does not model the \emph{user purpose} for which a product is being evaluated. By \emph{user purpose} we mean the primary use case for which a reviewer acquired the product --- for 
example, a student buying a laptop for coursework, a professional needing it for office tasks, or a gamer seeking high graphics performance. The rise of large language models (LLMs) offers a scalable path toward richer review annotation: rather than relying on hand-crafted rules or limited supervised corpora, LLMs can classify and score reviews across multiple semantic dimensions with minimal supervision~\cite{wang2023chatgpt}.

In this paper, we present \sysname, an end-to-end framework for \textit{purpose-aware product ranking}, offering on three main contributions:

\begin{enumerate}
    \item \textbf{A large-scale annotated review dataset.} We collect 50,949 reviews for 4,834 laptop products and annotate each review with a user-purpose label using an LLM, validated against 1,500 manual annotations (inter-rater $\kappa = 0.55$; LLM--human $\kappa = 0.58$, accuracy $64.7\%$).

    \item \textbf{A weighted aspect-rating formula.} We define a scoring function $A(p,c) = \tfrac{2}{3} \bar{v}_p^c + \tfrac{1}{3} \bar{R}_p + 0.02 \cdot \log(1 + n_p^c)$ that combines purpose-specific mean ratings ($\bar{v}_p^c$), overall product ratings ($\bar{R}_p$), and a logarithmic review-count bonus, yielding interpretable and purpose-conditioned ranking scores.

    \item \textbf{Two controlled user studies.} We recruit $N=50$ participants via Prolific for an interleaved relevance ranking study where they rate 10 laptop products under \textit{Student} and \textit{Professional} category respectively, comparing our aspect-aware ranking against a Bayesian average baseline. Our results show that \sysname significantly outperforms the traditional baseline on nDCG@10 in both the \textit{Student} condition ($\Delta=+0.058$, $p<0.001$, $d=0.97$) and the \textit{Professional} condition ($\Delta=+0.044$, $p<0.001$, $d=1.34$), demonstrating that decomposing aggregate ratings into purpose-aware rating scores leads to rankings that users find substantially more relevant.
\end{enumerate}

\section{Related Work}
\label{sec:related}

\subsection{Aspect-Based Sentiment Analysis}
Aspect-Based Sentiment Analysis (ABSA) aims to identify opinion targets within text and assign sentiment polarities~\cite{liu2012sentiment, pontiki2014semeval}.
Early work relied on lexicon-based approaches~\cite{hu2004mining}; later efforts applied deep neural models to joint aspect extraction and polarity classification~\cite{sun2019utilizing, zhang2022survey}.
More recent work exploits pretrained transformers for end-to-end ABSA~\cite{xu2020position, yan2021unified}.
However, these methods rarely address the usage \emph{purpose} of the reviewer. The usage purpose is a high-level information about the use case for which the reviewer used the product; an aspect that is frequently mentioned in product descriptions~\cite{papenmeier2020modern}. We argue that usage purpose is essential for contextualizing aspect opinions. 

\subsection{Review Aggregation and Product Rating}
Aggregate product ratings suffer from well-documented biases including J-shaped distributions, social influence effects~\cite{muchnik2013social}, and temporal drift~\cite{ding2005time}. Several works propose to improve aggregation by weighting reviewer credibility~\cite{hu2020reviewer}, review helpfulness votes~\cite{liu2008modeling}, or recency~\cite{xie2024analytical}.
Our approach differs by conditioning the aggregation on user purpose rather than reviewer quality --- to our knowledge the first aggregation method to exploit purpose-specific review signals for product ranking~\cite{papenmeier2022undr}.

\subsection{LLMs for Review Annotation}
LLMs have emerged as powerful zero-shot and few-shot annotators for NLP tasks~\cite{ramesh2025review, brown2020language}.
Gilardi et al.~\cite{gilardi2023chatgpt} demonstrate that ChatGPT~(GPT-3.5) can match or exceed crowd workers on many text classification tasks.
In the e-commerce domain, Boughanmi et al.~\cite{boughanmi2025reviews} use LLMs for product attribute extraction from reviews. We extend this line of work to user-purpose classification, a novel annotation dimension for review corpora.

\subsection{Personalized and Context-Aware Ranking}
Personalized ranking in e-commerce typically relies on collaborative filtering or session-based models~\cite{hidasi2016session, sun2019bert4rec}.
Context-aware retrieval methods incorporate query intent or user demographics~\cite{jannach2024survey, adomavicius2010context}.
Closest to our work, Papenmeier et al.~\cite{papenmeier2022undr} 
propose a user-needs-driven ranking method for e-commerce 
that accounts for explicit customer needs via facet 
popularity, but does not condition on reviewer purpose 
when aggregating review signals. Similarly, Bi et 
al.~\cite{bi2021learning} incorporate aspect-level 
signals from reviews for personalised product search, 
but neither models reviewer purchase purpose nor 
conducts a controlled relevance evaluation.

Controlled user studies are the gold standard for evaluating 
perceived ranking quality~\cite{kelly2009methods}.
Within-subjects designs, in which each participant evaluates 
multiple system variants, are particularly well-suited for 
ranking comparisons as they control for individual differences 
in relevance judgement and require smaller participant 
samples~\cite{liu2019interactive}.
Our study adopts this design, adapting it to the product 
ranking setting by conditioning the evaluation on explicit 
user-purpose scenarios.

\section{Dataset Collection and Annotation}
\label{sec:dataset}

\subsection{Data Collection}
\label{sec:datacollection}

We collected product and review data from a major e-commerce platform in 2023 using systematic extraction of publicly available product pages and customer reviews.
The final corpus consists of \textbf{50,949 reviews} across \textbf{4,834 laptop products}.
We focus on the laptop category, as laptops are multi-purpose devices purchased by users with heterogeneous needs (\eg students, professionals, gamers), making the purpose dimension especially meaningful.

Each product record includes: product title, brand, price, technical specifications~(e.g., CPU, RAM, storage, display, battery), and overall aggregate rating~(the platform-computed mean star rating across all reviews, displayed on the product page). Each review record includes: review text, individual reviewer star rating (1--5), review timestamp, helpfulness count, and verified purchase status. Table~\ref{tab:dataset_stats} summarizes the dataset statistics.
 
\begin{table}[h]
\centering
\caption{Dataset Statistics}
\label{tab:dataset_stats}
\begin{tabular}{lr}
\toprule
Total products & 4,834 \\
Total reviews & 50,949 \\
Avg.\ reviews per product & 10.5 \\
Products with non-null rating data & 3,098 \\
\bottomrule
\end{tabular}
\end{table}
\subsection{Manual Annotation and Validation}
\label{sec:manual_annotation}

We define six \emph{user-purpose} categories derived from recurring usage contexts observed across the 50,949 reviews in our corpus:

\begin{itemize}
    \item \textbf{Student:} Focus on portability, battery life, price-value ratio, academic software compatibility.
    \item \textbf{Gaming:} Focus on GPU performance, display refresh rate, cooling, gaming-specific features.
    \item \textbf{Professional:} Focus on processing power, reliability, keyboard quality, build quality, display accuracy.
    \item \textbf{Creative:} Focus on display color accuracy, stylus support, graphics performance, storage.
    \item \textbf{Travel:} Focus on weight, battery life, durability, connectivity.
    \item \textbf{Personal:} General home/everyday use; balanced or unspecified requirements.
\end{itemize}
Additionally, we add a seventh label to cover reviews that do not contain information about a purpose:
\begin{itemize}
    \item \textbf{None:} Does not mention a review purpose and is too short to implicitly derive a usage purpose.
\end{itemize}
 
To assess annotation quality, two trained annotators independently labeled a random sample of \textbf{1,500 reviews}.
Annotators received written guidelines and attended a training session before annotation.
 
\noindent\textbf{Gold standard definition.}
Of the 1,500 reviews, 351 were labeled by both annotators.
The gold standard label for each review was defined as follows:
\begin{itemize}
    \item \textbf{If annotators agree} (the same label was assigned by both annotators): the agreed label is the gold standard.
    \item \textbf{If annotators disagree} (two different labels were assigned by both annotators): the review was excluded from the LLM--human accuracy computation, as no unambiguous gold label could be established. These cases contribute to the inter-annotator $\kappa$ calculation but not to LLM--human comparison.
    \item \textbf{If only one annotator labeled the review}: that annotator's label is used as the gold standard for LLM--human comparison.
\end{itemize}
This yielded 620 reviews with a usable gold standard label for LLM--human agreement computation.

\begin{table}[h]
\centering
\caption{LLM-classified reviews per purpose category}
\label{tab:purpose_dist}
\begin{tabular}{lr}
\toprule
\textit{Purpose} & \textit{Reviews (share)} \\
\midrule
Professional & 6,224 (12.2\%) \\
Student      & 3,802 (7.5\%) \\
Personal     & 3,777 (7.4\%) \\
Gaming       & 1,991 (3.9\%) \\
Travel       & 837 (1.6\%) \\
Creative     & 739 (1.5\%) \\
\midrule
Total classified & 17,370 (34.1\%) \\
\bottomrule
\end{tabular}
\end{table}

\subsection{LLM-Based Purpose Annotation}
\label{sec:llm_annotation}

We used \textbf{LLaMA~3}~\cite{grattafiori2024llama} to annotate each of the 50,949 reviews with exactly one purpose label (or \textit{none} if no purpose signal was detectable).
LLaMA~3 was selected for its strong instruction-following capabilities, open-source availability, and suitability for large-scale offline batch inference without API rate constraints.
The prompt instructed the model to infer the reviewer's primary use context from the review text and assign the most appropriate label from the seven labels (six purpose categories and the \textit{none} category).
The prompt follows a few-shot format with annotated examples per category to guide consistent classification.
Of the 50,949 reviews, 17,370 (34.1\%) received a non-\textit{none} purpose label and were used for downstream aspect-score computation.
 
We computed inter-annotator agreement using Cohen's $\kappa$ on the 351 doubly-annotated reviews, and LLM--human agreement as Cohen's $\kappa$ and accuracy against the gold-standard labels on the 620 reviews where the LLM assigned a non-\textit{none} label and a gold standard was available.
 
\begin{table}[h]
\centering
\caption{Annotation Agreement Summary}
\label{tab:iaa}
\begin{tabular}{lcc}
\toprule
\textbf{Pair} & \textbf{$\kappa$} & \textbf{Accuracy} \\
\midrule
Annotator 1 vs.\ Annotator 2 ($n=351$) & 0.55 & 63.5\% \\
LLM vs.\ Human gold ($n=620$)           & 0.58 & 64.7\% \\
\bottomrule
\end{tabular}
\end{table}
 
\begin{table}[h]
\centering
\caption{Per-category LLM--Human Cohen's $\kappa$ ($n=620$)}
\label{tab:per_cat_kappa}
\begin{tabular}{lcc}
\toprule
\textbf{Category} & \textbf{$\kappa$} & \textbf{Interpretation} \\
\midrule
Student      & 0.80 & Substantial \\
Creative     & 0.75 & Substantial \\
Gaming       & 0.75 & Substantial \\
Travel       & 0.64 & Substantial \\
Personal     & 0.27 & Fair \\
Professional & 0.23 & Fair \\
\bottomrule
\end{tabular}
\end{table}
 
The inter-annotator $\kappa = 0.55$ indicates moderate agreement.
We deliberately chose a single-label annotation scheme rather than multi-label, as our goal is to identify the \emph{primary} purchase purpose of each reviewer --- the dominant use case that most influences their rating --- rather than all possible uses.
A reviewer who buys a laptop mainly for student work but occasionally uses it for gaming contributes a student-purpose signal; assigning multiple labels would dilute this signal and complicate the weighted aggregation in Eq.~\ref{eq:aspect_score}.
The LLM--human $\kappa = 0.58$ is comparable to inter-human agreement, confirming suitability for large-scale annotation.
The LLM performs best on categories with distinctive vocabulary (\textit{Student}, \textit{Gaming}, \textit{Creative}) --- reviews in these categories tend to contain unambiguous purpose markers such as ``coursework'', ``fps'', or ``video editing'' --- and shows lower agreement on \textit{Personal} and \textit{Professional}, whose reviews share generic positive language (\eg ``great for everyday use'', ``works perfectly for my needs'') that does not reliably signal one purpose over the other.

\section{Aspect-Rating Computation}
\label{sec:model}

\subsection{Problem Formulation}
\label{sec:formulation}

Let $\mathcal{P}$ denote the set of products and $\mathcal{C} = \{$Student, Gaming, Professional, Creative, Travel, Personal$\}$ the set of purpose categories.
For each product $p \in \mathcal{P}$, let $R_p = \{r_1, r_2, \ldots, r_N\}$ denote its set of $N$ reviews, where each review $r_i$ is associated with:
\begin{itemize}
    \item $v_i \in [1, 5]$: the reviewer's star rating for review $r_i$,
    \item $c_i \in \mathcal{C}$: the LLM-assigned purpose label,
    \item $\bar{R}_p \in [1, 5]$: the product's overall aggregate rating.
\end{itemize}

Our goal is to compute, for each product $p$ and each purpose $c \in \mathcal{C}$, a scalar \emph{aspect score} $A(p, c)$ that reflects how well the product serves users with purpose $c$.

\subsection{Aspect-Rating Formula}
\label{sec:formula}

We define the aspect score $A(p, c)$ for product $p$ under purpose $c$ as a two-component function comprising a \textbf{base score} and a \textbf{review-count bonus}.

\noindent\textbf{Base score.}
The base score is a convex combination of the purpose-specific rating and the overall product rating:

\begin{equation}
\text{base}(p, c) = \lambda \cdot \bar{v}_p^c + (1-\lambda) \cdot \bar{R}_p,
\qquad \lambda = \tfrac{2}{3}
\label{eq:base}
\end{equation}

where $\bar{v}_p^c$ is the mean star rating of all reviews for product $p$ assigned purpose label $c$, and $\bar{R}_p \in [1,5]$ is the product's overall aggregate rating.
The interpolation weight $\lambda$ controls the relative influence of purpose-specific and purpose-agnostic evidence; its choice is motivated in the design rationale below.
Because $\lambda + (1-\lambda) = 1$, the base score is itself bounded in $[1,5]$, inheriting the range of the underlying star ratings.

Formally, let $R_p^c = \{r_i \in R_p : c_i = c\}$ be the set of purpose-$c$ reviews for product $p$, with count $n_p^c = |R_p^c|$. Then:

\begin{equation}
\bar{v}_p^c = \frac{1}{n_p^c} \sum_{r_i \in R_p^c} v_i
\label{eq:mean_rating}
\end{equation}

\noindent\textbf{Review-count bonus.}
To reward products that have attracted more purpose-relevant reviews, we add a small logarithmic bonus:

\begin{equation}
\text{bonus}(p, c) = 0.02 \cdot \log\!\left(1 + \max(0,\, n_p^c)\right)
\label{eq:bonus}
\end{equation}

The $\log(1 + \cdot)$ function ensures the bonus is monotonically increasing but grows slowly, preventing highly-reviewed products from dominating solely on volume.

\noindent\textbf{Final aspect score.}
Combining both components:

\begin{equation}
\boxed{A(p, c) = \tfrac{2}{3} \bar{v}_p^c \;+\; \tfrac{1}{3} \bar{R}_p \;+\; 0.02 \cdot \log(1 + n_p^c)}
\label{eq:aspect_score}
\end{equation}

\noindent\textbf{Design rationale for $\lambda$.}
The base score is a convex combination of two estimators of a product's quality \emph{for purpose $c$}.
The purpose-specific mean $\bar{v}_p^c$ is the \emph{direct} estimator: it is computed only from reviewers who used the product for purpose $c$ and is therefore unbiased with respect to the target quantity.
However, it is estimated from a small sample --- products in our corpus average 10.5 reviews before purpose filtering, and considerably fewer after --- and consequently has high variance.
The global mean $\bar{R}_p$ is the \emph{indirect} estimator: it pools reviews across all purposes and is therefore biased for purpose $c$, but is computed from substantially more observations and has correspondingly low variance.

Combining them as $\text{base}(p,c) = \lambda \bar{v}_p^c + (1-\lambda)\bar{R}_p$ is a shrinkage estimator: the direct estimate is pulled toward the pooled product mean in proportion to $1-\lambda$.
This is the same bias--variance trade-off that motivates the Bayesian average used as our baseline (Eq.~\ref{eq:baseline}), in which sparsely-reviewed products are shrunk toward the corpus mean $C$.
The distinction is that we shrink toward a \emph{product-level} rather than a corpus-level anchor, which stabilises the purpose-specific estimate while preserving product identity.

We set $\lambda = 2/3$, giving the direct estimator twice the weight of the indirect one.
This expresses our central hypothesis within the estimator itself: for a user with a stated purpose, the judgements of reviewers sharing that purpose are the more informative evidence, while the global rating acts as a stabilising prior rather than a competing signal.
The two natural alternatives are inadequate for this task: $\lambda = 1$ reduces the score to the raw purpose-specific mean, which is unstable for products with only one or two purpose-matched reviews, whereas $\lambda = 1/2$ treats purpose-specific and purpose-agnostic evidence as equally informative, contradicting the premise of the method.
We therefore adopt $\lambda = 2/3$ as the simplest value expressing a clear but not absolute preference for purpose-specific evidence.
We state explicitly that $\lambda$ was fixed \emph{a priori} from this reasoning and was not tuned on held-out data; we return to this in Section~\ref{sec:limitations}.

\noindent\textbf{Scale of the review-count bonus.}
The logarithmic term is scaled to be negligible by construction.
With coefficient $0.02$, the bonus contributes at most a small fraction of the base score range $[1,5]$ over the review counts observed in our corpus, and therefore acts as a tie-breaker between products with otherwise comparable ratings rather than as a driver of the ranking.
Because ranking depends only on the relative ordering of scores, any monotone rescaling of $A(p,c)$ leaves the induced ranking unchanged.

\subsection{Product Ranking by Aspect Score}
\label{sec:ranking}

Given a user-specified purpose $c$, products are ranked in descending order of $A(p, c)$.
This directly replaces the traditional aggregate-rating ranking, in which products are sorted by $\bar{R}_p$ regardless of user purpose.

\subsection{Traditional Baseline: Bayesian Average Ranking}
\label{sec:baseline}

As our purpose-agnostic baseline we adopt the \textbf{Bayesian 
average}~\cite{imdb2024ratings, xie2013mathematical}, a 
review-count-weighted rating formula publicly documented by 
IMDb~\cite{imdb2024ratings} and formally studied in the 
context of Amazon and TripAdvisor product ratings~\cite{xie2013mathematical}.
Amazon adopted a similar weighted rating approach in 
2015~\cite{bishop2015amazon}, moving away from a simple 
arithmetic mean toward a system that accounts for review 
recency, helpfulness, and volume.

\begin{equation}
B(p) = \frac{n_p}{n_p + m} \cdot \bar{v}_p \;+\; \frac{m}{n_p + m} \cdot C
\label{eq:baseline}
\end{equation}

where $n_p$ is the total review count for product $p$, $\bar{v}_p$ is its mean star rating across \emph{all} reviews regardless of purpose label, $C$ is the global mean rating across all products in the corpus, and $m$ is a confidence threshold set to the 25th percentile of review counts across all products.

\begin{table}[h]
\centering
\caption{Bayesian baseline parameters derived from the dataset}
\label{tab:bayesian_params}
\small
\begin{tabularx}{\columnwidth}{@{}clX@{}}
\toprule
\textbf{Parameter} & \textbf{Value} & \textbf{Description} \\
\midrule
Products used & 3,098 & Products with sufficient review data \\
$C$ & 4.14 & Global mean rating across all products \\
$m$ & 7    & 25th percentile of product review counts across 3,098 products; products with fewer than 7 reviews are pulled toward $C$ \\
\bottomrule
\end{tabularx}
\end{table}

The concrete baseline formula instantiated on our dataset is:
\begin{equation}
B(p) = \frac{n_p}{n_p + 7} \cdot \bar{v}_p \;+\; \frac{7}{n_p + 7} \cdot 4.14
\label{eq:baseline_concrete}
\end{equation}

Products are ranked in descending order of $B(p)$.

\noindent\textbf{Why Bayesian over raw star sort.}
A pure star-rating sort is unreliable in our dataset: the top-ranked products under a naive sort are products with only 2--4 reviews all rated 5.0$\star$, which provides negligible statistical evidence.
The Bayesian average corrects this by pulling low-evidence products toward the global mean $C=4.14$, producing rankings that jointly reflect rating quality and evidence quantity --- a mechanism adopted by major platforms such as IMDb for its ranking~\cite{imdb2024ratings} and approximating the weighted rating system Amazon introduced in 2015~\cite{bishop2015amazon}.

\noindent\textbf{Relation to the baseline.}
The Bayesian baseline $B(p)$ aggregates \emph{all} $n_p$ reviews of a product regardless of their LLM-assigned purpose label, whereas \sysname aggregates the $n_p^c$ reviews labelled with purpose $c$ and anchors the result on the same product-level rating $\bar{R}_p$.
We selected this baseline because it reflects how major platforms actually rank products~\cite{imdb2024ratings, bishop2015amazon}, making the comparison realistic rather than a comparison against a deliberately weak alternative.

We note that the two systems differ in two respects simultaneously: the review set over which aggregation is performed (purpose-filtered versus unfiltered), and the functional form of the aggregation (a fixed-weight convex combination with a logarithmic bonus versus Bayesian shrinkage toward the corpus mean).
Our study therefore establishes that purpose-aware ranking outperforms a realistic platform baseline, but it does not isolate the contribution of purpose conditioning from that of the aggregation function.
Disentangling the two --- for instance by evaluating Eq.~\ref{eq:aspect_score} computed over all reviews irrespective of purpose label --- is a necessary next step, which we discuss in Section~\ref{sec:limitations}.

\section{User Study}
\label{sec:study}
 
\subsection{Study Design}
\label{sec:design}
 
We conducted a controlled study of users within-subjects to evaluate whether the aspect-based ranking conditioned on purpose improves perceived relevance compared to the traditional aggregate ranking.
 
\noindent\textbf{Task.}
Participants were asked to evaluate laptops for a given purchase scenario.
We focused on two conditions:
 
\begin{itemize}
    \item \textbf{Student condition:} \textit{``You are buying a laptop for a friend. Your friend is a university student who mainly needs it for online classes, note-taking, and school work.''}
    \item \textbf{Professional condition:} \textit{``You are buying a laptop for a friend. Your friend is a working professional who mainly needs a laptop for office work, productivity tasks, online meetings, and everyday professional use.''}
\end{itemize}

Although six purpose categories were defined, the user study focuses on the \textit{Student} and \textit{Professional} conditions for two reasons.
First, these are the two most represented categories in the LLM-annotated corpus (Student 7.5\%, Professional 12.2\%), providing the most reliable purpose-specific rating estimates.
Second, when Prolific participants were asked which purpose best described their laptop use, the overwhelming majority selected Student or Professional, confirming that these two groups are most naturally represented in our recruitment pool.
The remaining four categories (\textit{Gaming}, \textit{Creative}, \textit{Travel}, \textit{Personal}) are incorporated into the ranking formula and are available for future evaluation but were excluded from the controlled user study due to insufficient participant representation.
 
\noindent\textbf{Stimuli.}
In each condition, participants were shown 20 laptops, each presented as a product card displaying the product name, image, key specifications, aggregate rating, and representative reviews.
Two ranking systems were compared:
 
\begin{itemize}
    \item \textbf{Baseline (Traditional):} Top 10 products ranked by $B(p)$ (Eq.~\ref{eq:baseline}) --- a purpose-agnostic, review-count-weighted aggregate rating computed over all reviews regardless of purpose label.
    \item \textbf{\sysname (Aspect-Aware):} Top 10 products ranked by $A(p, c)$ (Eq.~\ref{eq:aspect_score}) for the relevant purpose $c$.
\end{itemize}
 
\noindent\textbf{Interleaved Presentation.}
Rather than showing participants two separate ranked lists, we employed a \emph{balanced interleaving} strategy~\cite{joachims2002optimizing, chapelle2012large} to construct a single 20-product list per participant.

The final 20-product display list was constructed by round-robin interleaving, alternating one product from each ranker.
The assignment of rankers to odd and even positions was randomised across participants: in half of all sessions, \sysname occupied odd positions ($1, 3, 5, \ldots, 19$) and the Baseline occupied even positions ($2, 4, 6, \ldots, 20$); in the other half, this assignment was reversed.
Each displayed list therefore contained exactly 10 products from each ranker, with position assignment balanced across participants to control for position bias.
 
\noindent\textbf{Duplicate handling.} Because both rankers drew from the same eligible product pool, the same product could in principle appear in both ranked lists.
In such cases, the product was retained at both positions and shown twice to the participant.
In the \textit{Student} condition, 0 duplicate products appeared across the two ranked lists, so the interleaved list contained 20 unique products.
In the \textit{Professional} condition, one product appeared in both the AspectRank and Baseline lists and was therefore displayed at two positions --- once in an odd position (AspectRank slot) and once in an even position (Baseline slot), resulting in 19 unique products across 20 display positions.
For this product, the relevance rating assigned at the AspectRank position was used in the AspectRank score computation, and the rating at the Baseline position was used for the Baseline score, consistent with the interleaving evaluation framework~\cite{chapelle2012large}.
  
\subsection{Interface}
\label{sec:interface}
 
We developed a custom web-based interface modeled on the design patterns of major e-commerce platforms, implemented in SoSci Survey.\footnote{https://www.soscisurvey.de/}
Each product card displayed: product name, price, and thumbnail image; alongside eight specification fields presented in a 2$\times$4 grid: \textit{screen} (inches), \textit{storage} (GB), \textit{processor} (GHz), \textit{RAM} (GB), \textit{operating system}, \textit{disk type}, \textit{battery}, and \textit{color}.
Where a specification was unavailable in the dataset, a dash (---) was shown in place of the value.
Participants rated each laptop on a 5-point relevance scale (1 = \textit{Not relevant at all} to 5 = \textit{Very relevant}) displayed to the right of the product card, with the question \textit{``How relevant is this laptop for your friend?''}

\noindent\textbf{Laptop selection.}
The target aspects laptops presented to participants were selected from our e-commerce corpus (collected 2023) using three criteria applied in order:
(1) the product had at least one purpose-matched review labelled by LLaMA~3 with the target condition (\ie at least one \textit{student}-labelled review for the Student condition and at least one \textit{professional}-labelled review for the Professional condition);
(2) the product had at least five of the eight displayed specification fields available (\ie non-missing values for screen size, storage, processor speed, RAM, operating system, disk type, battery, or colour); and
(3) the product had a valid overall rating and a publicly accessible thumbnail image.
This yielded 921 eligible products for the Student condition and 1,439 for the Professional condition.
The top 10 products from each eligible pool, ranked by their \sysname aspect score $A(p,c)$ for the target condition, were selected for presentation.
A scenario reminder was shown at the top of each ranking page, and the interface did not reveal which ranking method was in use to minimise demand characteristics.
 
\subsection{Participants}
\label{sec:participants}
 
We conducted two recruitment sessions via Prolific\footnote{\url{https://www.prolific.com/}}, one per condition. Participants were not informed in advance that the study targeted users with a specific usage focus; the purchase scenario was revealed only upon starting the task. This blind recruitment approach was chosen to avoid self-selection bias. At the start of the survey, participants were asked a purpose-screening question: \textit{``What are you mainly using a laptop for?''} with seven options: Student, Professional, Travelling, Gaming, Creative, Personal, and Other (free text).
 
\noindent\textbf{Student condition recruitment.}
For the Student condition, participants were screened with the following Prolific eligibility criteria: age 18--35 and confirmed student status.
Participants who selected \textit{Student} in the purpose-screening question were retained for analysis.
 
\noindent\textbf{Professional condition recruitment.}
For the Professional condition, no occupation-based Prolific screener was applied during recruitment. Participants who selected \textit{Professional} in the purpose-screening question were retained for analysis.
 
\noindent\textbf{Exclusion criteria.}
Within each session, we applied two exclusion criteria.
First, participants who spent fewer than 60 seconds on a ranking page were excluded to ensure thorough engagement with the product list.
Second, participants who selected any purpose other than the target condition (\eg Travelling, Gaming, Creative, Personal, or Other) in the screening question were excluded, as their self-reported use case did not align with the evaluated condition.

In total, 70 participants were recruited across both conditions, of whom 50 contributed to the main analyses ($N=32$ Student, $N=18$ Professional).
The remaining 20 participants were excluded due to purpose misalignment or insufficient engagement time.

\subsection{Evaluation Metrics}
\label{sec:metrics}

\noindent\textbf{Mean Relevance Score (MRS).}
For a ranked list $L = [p_1, p_2, \ldots, p_{10}]$ and participant-assigned relevance scores $\{s_i\}$:
\begin{equation}
\text{MRS} = \frac{1}{10} \sum_{i=1}^{10} s_i
\label{eq:mrs}
\end{equation}

\noindent\textbf{Normalized Discounted Cumulative Gain (nDCG).}
nDCG measures ranking quality accounting for position:
\begin{equation}
\text{DCG@}k = \sum_{i=1}^{k} \frac{2^{s_i} - 1}{\log_2(i + 1)}, \quad
\text{nDCG@}k = \frac{\text{DCG@}k}{\text{IDCG@}k}
\label{eq:ndcg}
\end{equation}
where $\text{IDCG@}k$ is the DCG of the ideal ranking.
We report nDCG@10 as the primary metric.

Statistical significance is assessed using the Wilcoxon signed-rank test (non-parametric paired test), with effect size reported as Cohen's $d$.

\section{Results}
\label{sec:results}

Table~\ref{tab:main_results} presents the main results comparing \sysname against the Bayesian baseline.
 
\begin{table}[h]
\centering
\small
\caption{User study results. $\dagger\dagger$ $p{<}0.01$;
$\dagger\dagger\dagger$ $p{<}0.001$ (Wilcoxon signed-rank test, Cohen's $d$).}
\label{tab:main_results}
\setlength{\tabcolsep}{4pt}
\begin{tabular}{llrrrr}
\toprule
\textbf{Cond.} & \textbf{System} & \textbf{MRS} & \textbf{SD} & \textbf{nDCG@10} & \textbf{SD} \\
\midrule
\multirow{3}{*}{\shortstack[l]{Student\\$N=32$}}
  & Traditional   & 2.794\phantom{$^{\dagger\dagger\dagger}$} & 0.550 & 0.864\phantom{$^{\dagger\dagger\dagger}$} & 0.059 \\
  & \sysname      & \textbf{2.934}\phantom{$^{\dagger\dagger\dagger}$} & 0.468 & \textbf{0.922}$^{\dagger\dagger\dagger}$ & 0.054 \\
  & $W$; $p$; $d$ & \multicolumn{2}{c}{150.5;\ 0.091;\ 0.31}
                  & \multicolumn{2}{c}{57.0;\ ${<}$0.001;\ 0.97} \\
\midrule
\multirow{3}{*}{\shortstack[l]{Prof.\\$N=18$}}
  & Traditional   & 2.572\phantom{$^{\dagger\dagger}$} & 0.661 & 0.890\phantom{$^{\dagger\dagger\dagger}$} & 0.050 \\
  & \sysname      & \textbf{2.922}$^{\dagger\dagger}$ & 0.552 & \textbf{0.934}$^{\dagger\dagger\dagger}$ & 0.034 \\
  & $W$; $p$; $d$ & \multicolumn{2}{c}{18.0;\ 0.006;\ 0.80}
                  & \multicolumn{2}{c}{7.0;\ ${<}$0.001;\ 1.34} \\
\bottomrule
\end{tabular}
\end{table}

\noindent\textbf{Student condition ($N=32$).} \sysname achieves MRS $= 2.934$ vs.\ Baseline $2.794$  ($\Delta=+0.140$, $d=0.31$), though this difference does not reach significance ($W=150.5$, $p=0.091$). For nDCG@10, the improvement is highly significant: $0.922$ vs.\ $0.864$ ($\Delta=+0.058$; $W=57.0$, $p<0.001$, $d=0.97$), a large effect.

\noindent\textbf{Professional condition ($N=18$).} Both metrics show statistically significant improvements. MRS increases from $2.572$ to $2.922$ ($\Delta=+0.350$; $W=18.0$, $p=0.006$, $d=0.80$), a large effect. nDCG@10 improves from $0.890$ to $0.934$ ($\Delta=+0.044$; $W=7.0$, $p<0.001$, $d=1.34$), a very large effect.

\subsection{Comparisons of conditions}

The \textit{Professional} condition shows a larger absolute gain in MRS ($\Delta=+0.350$, $d=0.80$) compared to the \textit{Student} condition  ($\Delta=+0.140$, $d=0.31$), suggesting that professional-purpose features are more severely underrepresented by aggregate ratings.
The nDCG@10 improvement is consistent across both conditions ($\Delta=+0.058$, $d=0.97$ for Student; $\Delta=+0.044$, $d=1.34$ 
for Professional), with a larger effect size in the Professional condition, suggesting that purpose-aware ranking reliably surfaces more relevant products at the top of the list regardless of user group, and that the benefit is particularly pronounced for professional users whose needs are least served by undifferentiated review aggregation.

\section{Discussion}
\label{sec:discussion}

\subsection{Why Purpose-Aware Ranking Helps}

Our results confirm that the aggregate star rating is an insufficient proxy for user-purpose-specific quality.
The weighted aspect-rating formula (Eq.~\ref{eq:aspect_score}) effectively surfaces products that are well-suited to a specific use context, even when their overall rating is moderate, by amplifying the signal from purpose-matched reviews with a 2:1 interpolation weight ($\lambda = 2/3$) over the global rating, supplemented by a logarithmic review-count bonus.
The consistently large effect sizes on nDCG@10 ($d=0.97$ and $d=1.34$, for the \textit{Student} and \textit{Professional} conditions respectively) suggest that the re-ordering induced by \sysname places more relevant products at higher ranks, which is the most impactful improvement for a user browsing the top of a list.
This aligns with the theoretical argument that review aggregation loses contextual information~\cite{mcauley2013hidden}.

\subsection{LLM Annotation as a Scalable Alternative}

The LLM--human agreement ($\kappa=0.58$, accuracy $64.7\%$) is comparable to inter-human agreement ($\kappa=0.55$), demonstrating that LLMs are viable annotators for this task at a fraction of the cost of manual labeling.
The lower agreement on \textit{Personal} and \textit{Professional} labels reflects the inherent ambiguity of these categories, which share overlapping linguistic signals.
Future work could use chain-of-thought prompting or dynamic exemplar retrieval to improve classification of ambiguous cases.

\subsection{Limitations}
\label{sec:limitations}

Several limitations should be acknowledged.

First, the interpolation weight $\lambda = 2/3$ was fixed \emph{a priori} from the bias--variance reasoning given in Section~\ref{sec:formula} rather than optimised against held-out data.
We therefore cannot claim that the reported results are optimal with respect to $\lambda$, nor characterise how sensitive ranking quality is to its exact value.
A sweep over $\lambda \in [0,1]$ with nDCG@10 as the objective would establish both, and is the most immediate extension of this work.

Second, the comparison against the Bayesian baseline varies both the review filtering and the aggregation function (Section~\ref{sec:baseline}); the independent contribution of purpose conditioning has not been isolated, and establishing it requires an ablation in which Eq.~\ref{eq:aspect_score} is applied to the unfiltered review set.

Third, the study focuses on a single product category (laptops); generalization to other categories (\eg clothing, home appliances) requires further investigation.
Fourth, the review corpus was collected in 2023, making it approximately two to three years old at the time of evaluation. For a fast-moving technical category like laptops, this means some reviewed specifications (\eg GPU models, battery benchmarks) may no longer reflect the current market, and the price field does not reflect current retail values. Future work should validate the framework on a continuously updated review stream.
Fifth, the user study evaluated only the Student and Professional conditions; the remaining four purpose categories (\textit{Gaming}, \textit{Creative}, \textit{Travel}, \textit{Personal}) are incorporated into the formula but have not yet been evaluated with human participants.
Sixth, the student-condition MRS improvement did not reach significance at the conventional $\alpha=0.05$ threshold ($p=0.091$), though the nDCG@10 effect is highly significant and large; a larger sample would provide greater power for the MRS test.
Seventh, annotation quality depends on the specific LLM version and prompt design; newer versions of LLaMA or other models may produce different label distributions, affecting reproducibility.
Finally, the framework does not currently account for dynamic shifts in user purpose over time or within a single session.

\section{Conclusion}
\label{sec:conclusion}

We presented \sysname, a framework for \emph{purpose-aware product ranking} that combines LLM-driven review annotation with a principled weighted aspect-rating formula. Across a dataset of 50,949 reviews and a user study with $N=50$ participants, \sysname significantly improves nDCG@10 over the Bayesian average baseline in both the Student condition ($N=32$, $\Delta=+0.058$, $p<0.001$, $d=0.97$) and the Professional condition ($N=18$, $\Delta=+0.044$, $p<0.001$, $d=1.34$). LLM annotation achieves  $\kappa=0.58$ against human gold-standard labels, comparable to inter-human agreement ($\kappa=0.55$), confirming scalability of the annotation approach.
Our work demonstrates that modeling user purpose---an underexplored dimension in prior ABSA and ranking literature---substantially benefits e-commerce product discovery.
Future work will extend the framework to additional product 
categories, validate on more recent product data, and explore 
personalized purpose inference from user browsing history.

\begin{acks}
The authors thank the study participants recruited via Prolific for their time and effort.
\end{acks}

\balance
\bibliographystyle{ACM-Reference-Format}
\bibliography{references}

@inproceedings{papenmeier2022undr,
  author    = {Papenmeier, Andrea and Hienert, Daniel and Sabbah, Firas and Fuhr, Norbert and Kern, Dagmar},
  title     = {{UNDR: User-Needs-Driven Ranking of Products in E-Commerce}},
  year      = {2022},
  maintitle = {The 45th International ACM SIGIR Conference on Research and Development in Information Retrieval (SIGIR)},
  booktitle = {Workshop On eCommerce (SIGIR eCom)},
}

@inproceedings{mcauley2013hidden,
  author    = {Julian McAuley and Jure Leskovec},
  title     = {Hidden Factors and Hidden Topics: Understanding Rating Dimensions with Review Text},
  booktitle = {Proceedings of the 7th ACM Conference on Recommender Systems (RecSys)},
  pages     = {165--172},
  year      = {2013},
  publisher = {ACM},
  address   = {New York, NY, USA}
}

@inproceedings{pontiki2014semeval,
  author    = {Maria Pontiki and Dimitris Galanis and John Pavlopoulos and Harris Papageorgiou and Ion Androutsopoulos and Suresh Manandhar},
  title     = {{SemEval-2014} Task 4: Aspect Based Sentiment Analysis},
  booktitle = {Proceedings of the 8th International Workshop on Semantic Evaluation (SemEval 2014)},
  pages     = {27--35},
  year      = {2014},
  publisher = {Association for Computational Linguistics}
}

@book{liu2012sentiment,
  author    = {Bing Liu},
  title     = {Sentiment Analysis and Opinion Mining},
  publisher = {Morgan {\&} Claypool Publishers},
  year      = {2012}
}

@inproceedings{hu2004mining,
  author    = {Minqing Hu and Bing Liu},
  title     = {Mining and Summarizing Customer Reviews},
  booktitle = {Proceedings of the 10th ACM SIGKDD International Conference on Knowledge Discovery and Data Mining (KDD)},
  pages     = {168--177},
  year      = {2004},
  publisher = {ACM},
  address   = {New York, NY, USA}
}

@inproceedings{sun2019utilizing,
  author    = {Chi Sun and Luyao Huang and Xipeng Qiu},
  title     = {Utilizing {BERT} for Aspect-Based Sentiment Analysis via Constructing Auxiliary Sentence},
  booktitle = {Proceedings of the 2019 Conference of the North American Chapter of the Association for Computational Linguistics: Human Language Technologies (NAACL-HLT)},
  pages     = {380--385},
  year      = {2019},
  publisher = {Association for Computational Linguistics}
}

@article{zhang2022survey,
  author    = {Wenxuan Zhang and Xin Li and Yang Deng and Lidong Bing and Wai Lam},
  title     = {A Survey on Aspect-Based Sentiment Analysis: Tasks, Methods, and Challenges},
  journal   = {IEEE Transactions on Knowledge and Data Engineering},
  volume    = {35},
  number    = {11},
  pages     = {11019--11038},
  year      = {2022},
  publisher = {IEEE}
}

@inproceedings{xu2020position,
  author    = {Lu Xu and Hao Li and Wei Lu and Lidong Bing},
  title     = {Position-Aware Tagging for Aspect Sentiment Triplet Extraction},
  booktitle = {Proceedings of the 2020 Conference on Empirical Methods in Natural Language Processing (EMNLP)},
  pages     = {2339--2349},
  year      = {2020},
  publisher = {Association for Computational Linguistics}
}

@inproceedings{yan2021unified,
  author    = {Hang Yan and Junqi Dai and Tuo Ji and Xipeng Qiu and Zheng Zhang},
  title     = {A Unified Generative Framework for Aspect-Based Sentiment Analysis},
  booktitle = {Proceedings of the 59th Annual Meeting of the Association for Computational Linguistics and the 11th International Joint Conference on Natural Language Processing (ACL-IJCNLP)},
  pages     = {2416--2429},
  year      = {2021},
  publisher = {Association for Computational Linguistics}
}

@inproceedings{liu2008modeling,
  author    = {Yang Liu and Xiangji Huang and Aijun An and Xiaohui Yu},
  title     = {Modeling and Predicting the Helpfulness of Online Reviews},
  booktitle = {Proceedings of the 2008 Eighth IEEE International Conference on Data Mining (ICDM)},
  pages     = {443--452},
  year      = {2008},
  publisher = {IEEE}
}

@article{wang2023chatgpt,
  title={Is ChatGPT a good sentiment analyzer? A preliminary study},
  author={Wang, Zengzhi and Xie, Qiming and Feng, Yi and Ding, Zixiang and Yang, Zinong and Xia, Rui},
  journal={arXiv preprint arXiv:2304.04339},
  year={2023}
}

@inproceedings{brown2020language,
  author    = {Tom B. Brown and Benjamin Mann and Nick Ryder and Melanie Subbiah and Jared Kaplan and Prafulla Dhariwal and Arvind Neelakantan and Pranav Shyam and Girish Sastry and Amanda Askell and Sandhini Agarwal and Ariel Herbert-Voss and Gretchen Krueger and Tom Henighan and Rewon Child and Aditya Ramesh and Daniel M. Ziegler and Jeffrey Wu and Clemens Winter and Christopher Hesse and Mark Chen and Eric Sigler and Mateusz Litwin and Scott Gray and Benjamin Chess and Jack Clark and Christopher Berner and Sam McCandlish and Alec Radford and Ilya Sutskever and Dario Amodei},
  title     = {Language Models are Few-Shot Learners},
  booktitle = {Advances in Neural Information Processing Systems},
  volume    = {33},
  pages     = {1877--1901},
  year      = {2020}
}

@article{gilardi2023chatgpt,
  author    = {Fabrizio Gilardi and Meysam Alizadeh and Ma{\"e}l Kubli},
  title     = {{ChatGPT} Outperforms Crowd Workers for Text-Annotation Tasks},
  journal   = {Proceedings of the National Academy of Sciences},
  volume    = {120},
  number    = {30},
  pages     = {e2305016120},
  year      = {2023},
  publisher = {National Academy of Sciences}
}

@inproceedings{hidasi2016session,
  author    = {Bal{\'a}zs Hidasi and Alexandros Karatzoglou and Linas Baltrunas and Domonkos Tikk},
  title     = {Session-Based Recommendations with Recurrent Neural Networks},
  booktitle = {Proceedings of the 4th International Conference on Learning Representations (ICLR)},
  year      = {2016}
}

@inproceedings{sun2019bert4rec,
  author    = {Fei Sun and Jun Liu and Jian Wu and Changhua Pei and Xiao Lin and Wenwu Ou and Peng Jiang},
  title     = {{BERT4Rec}: Sequential Recommendation with Bidirectional Encoder Representations from Transformer},
  booktitle = {Proceedings of the 28th ACM International Conference on Information and Knowledge Management (CIKM)},
  pages     = {1441--1450},
  year      = {2019},
  publisher = {ACM},
  address   = {New York, NY, USA}
}

@article{kelly2009methods,
  author    = {Diane Kelly},
  title     = {Methods for Evaluating Interactive Information Retrieval Systems with Users},
  journal   = {Foundations and Trends in Information Retrieval},
  volume    = {3},
  number    = {1--2},
  pages     = {1--224},
  year      = {2009},
  publisher = {Now Publishers}
}

@article{grattafiori2024llama,
  author    = {Aaron Grattafiori and Abhimanyu Dubey and Abhinav Jauhri and others},
  title     = {The {Llama 3} Herd of Models},
  journal   = {arXiv preprint arXiv:2407.21783},
  year      = {2024}
}

@misc{imdb2024ratings,
  author       = {{IMDb}},
  title        = {Ratings {FAQ} -- How are the ratings calculated?},
  howpublished = {\url{https://help.imdb.com/article/imdb/track-movies-tv/ratings-faq/G67Y87TFYYP6TWAV}},
  year         = {2024},
  note         = {Accessed: May 2026}
}

@article{chapelle2012large,
  author    = {Olivier Chapelle and Thorsten Joachims and Filip Radlinski and Yisong Yue},
  title     = {Large-Scale Validation and Analysis of Interleaved Search Evaluation},
  journal   = {ACM Transactions on Information Systems},
  volume    = {30},
  number    = {1},
  pages     = {6:1--6:41},
  year      = {2012},
  publisher = {ACM}
}

@article{hu2020reviewer,
  title={Reviewer credibility and sentiment analysis based user profile modelling for online product recommendation},
  author={Hu, Shigang and Kumar, Akshi and Al-Turjman, Fadi and Gupta, Shivam and Seth, Simran and others},
  journal={Ieee Access},
  volume={8},
  pages={26172--26189},
  year={2020},
  publisher={IEEE}
}

@article{xie2024analytical,
  title={Analytical and Empirical Study of Herding Effects in Recommendation Systems},
  author={Xie, Hong and Zhong, Mingze and Lian, Defu and Wang, Zhen and Chen, Enhong},
  journal={arXiv preprint arXiv:2408.10895},
  year={2024}
}

@article{boughanmi2025reviews,
  title={From Reviews to Actionable Insights: An LLM-Based Approach for Attribute and Feature Extraction},
  author={Boughanmi, Khaled and Jedidi, Kamel and Jedidi, Nour},
  journal={arXiv preprint arXiv:2510.16551},
  year={2025}
}

@inproceedings{bi2021learning,
  title={Learning a fine-grained review-based transformer model for personalized product search},
  author={Bi, Keping and Ai, Qingyao and Croft, W Bruce},
  booktitle={Proceedings of the 44th international ACM SIGIR conference on research and development in information retrieval},
  pages={123--132},
  year={2021}
}

@book{liu2019interactive,
  title={Interactive IR user study design, evaluation, and reporting},
  author={Liu, Jiqun and Shah, Chirag},
  year={2019},
  publisher={Morgan \& Claypool Publishers}
}

@article{xie2013mathematical,
  title={Mathematical modeling of product rating: sufficiency, misbehavior and aggregation rules},
  author={Xie, Hong and Lui, John},
  journal={arXiv preprint arXiv:1305.1899},
  year={2013}
}

@article{bishop2015amazon,
  title={Amazon changes its key formula for calculating product ratings and displaying reviews},
  author={Bishop, Todd},
  journal={GeekWire (June 20), http://www. geekwire. com/2015/amazon-changes-its-influen tial-formula-for-calculating-product-ratings},
  year={2015}
}

@inproceedings{papenmeier2020modern,
author = {Papenmeier, Andrea and Sliwa, Alfred and Kern, Dagmar and Hienert, Daniel and Aker, Ahmet and Fuhr, Norbert},
title = {'A Modern Up-To-Date Laptop' - Vagueness in Natural Language Queries for Product Search},
year = {2020},
isbn = {9781450369749},
publisher = {Association for Computing Machinery},
address = {New York, NY, USA},
url = {https://doi.org/10.1145/3357236.3395489},
doi = {10.1145/3357236.3395489},
booktitle = {Proceedings of the 2020 ACM Designing Interactive Systems Conference},
pages = {2077–2089},
numpages = {13},
location = {Eindhoven, Netherlands},
series = {DIS '20}
}

@article{muchnik2013social,
  title={Social influence bias: A randomized experiment},
  author={Muchnik, Lev and Aral, Sinan and Taylor, Sean J},
  journal={Science},
  volume={341},
  number={6146},
  pages={647--651},
  year={2013},
  publisher={American Association for the Advancement of Science}
}

@inproceedings{ding2005time,
  title={Time weight collaborative filtering},
  author={Ding, Yi and Li, Xue},
  booktitle={Proceedings of the 14th ACM international conference on Information and knowledge management},
  pages={485--492},
  year={2005}
}

@inproceedings{joachims2002optimizing,
  title={Optimizing search engines using clickthrough data},
  author={Joachims, Thorsten},
  booktitle={Proceedings of the eighth ACM SIGKDD international conference on Knowledge discovery and data mining},
  pages={133--142},
  year={2002}
}

@article{jannach2024survey,
  title={A survey on intent-aware recommender systems},
  author={Jannach, Dietmar and Zanker, Markus},
  journal={ACM Transactions on Recommender Systems},
  volume={3},
  number={2},
  pages={1--32},
  year={2024},
  publisher={ACM New York, NY}
}

@incollection{adomavicius2010context,
  title={Context-aware recommender systems},
  author={Adomavicius, Gediminas and Tuzhilin, Alexander},
  booktitle={Recommender systems handbook},
  pages={217--253},
  year={2010},
  publisher={Springer}
}

@article{ramesh2025review,
  title={A review on NLP zero-shot and few-shot learning: methods and applications},
  author={Ramesh, G and Sahil, Mahammad and Palan, Shashank A and Bhandary, Darshan and Ashok, Teli Abhishek and Shreyas, J and Sowjanya, N},
  journal={Discover Applied Sciences},
  volume={7},
  number={9},
  pages={966},
  year={2025},
  publisher={Springer}
}

\end{document}